\documentclass{article}
\pdfoutput=1
\usepackage[english]{babel}

\usepackage[letterpaper,top=2cm,bottom=2cm,left=3cm,right=3cm,marginparwidth=1.75cm]{geometry}

\usepackage{amsmath}
\usepackage{graphicx}
\usepackage[colorlinks=true, allcolors=blue]{hyperref}

\newcommand{\aff}[1]{$^{\mathrm{#1}}$}
\newcounter{myappendix}
\renewcommand{\themyappendix}{\Alph{myappendix}}

\newcommand{\myappendix}[1]{%
    \par\medskip
    \refstepcounter{myappendix}%
    \noindent
    {\raggedright\bfseries
    APPENDIX \themyappendix: #1\par}
    \nobreak\smallskip
}
\title{Compiling High-Dimensional Grover's Algorithm with Programmable Multi-Plane Light Conversion}

\author{ 
Zhaoxian Zhang\aff{1}, Peiming Li\aff{1}, Han Xu\aff{1}, Xiaojin Chen\aff{1}, Chaohui Zhou\aff{1}, Yafei Sun\aff{1},\\ Xiaofeng Song\aff{1}, Mengyu Xie\aff{1}, C. L. Liu\aff{1}, Baoqing Sun\aff{1,*}}

\vspace{3mm}

\date{%
    \small{
    \aff{1}School of Information Science and Engineering, Shandong University, Qingdao, 266237,
    China\\
    \textcolor{blue}{baoqing.sun@sdu.edu.cn }} \\
    \today
}

\begin{document}
\maketitle

\begin{abstract}
Programmable unitary transformations are essential to photonic quantum information processing and the development of quantum processors. By exploiting the transverse spatial modes of photons, multi-plane light conversion (MPLC) provides a versatile platform for manipulating high-dimensional quantum states. While previous studies have extensively explored its capabilities in quantum state manipulation and measurement, here we investigate MPLC as a programmable platform for computational operations. We represent the prescribed coherent evolution of a computational task as a single target unitary and jointly optimize the phase profiles of a multi-plane light converter to approximate it. We demonstrate this approach using Grover's algorithm by programming the same 5-plane system for different search-space dimensions, marked-state configurations, and iteration counts. In the 4-dimensional search space, process tomography of all four single-target Grover operators yields a mean process fidelity of 88.63\(\%\). In 8- and 16-dimensional search spaces, we measure the output distributions for both single- and multiple-target configurations and observe the rise and fall of the single-target probability as the compiled iteration count increases. These results demonstrate the task-level reconfigurability of MPLC and highlight its potential for programmable high-dimensional photonic quantum information processing.
\end{abstract}

\section{Introduction}

Quantum computing exploits quantum effects, including superposition, interference, and entanglement, to process information, offering computational advantages for certain tasks \cite{bennett2000quantum,nielsen2000quantum,harrow2017quantum}. Research in quantum computing has progressed across several physical platforms, including superconducting circuits \cite{arute2019quantum}, trapped-ion systems \cite{debnath2016demonstration,pino2021demonstration}, neutral atoms \cite{bluvstein2024logical,graham2022multi}, and photonic systems \cite{zhong2020quantum,madsen2022quantum}. Among these platforms, photonic systems have emerged as a promising approach to quantum computing, as evidenced by experimental demonstrations of quantum computational advantage \cite{zhong2020quantum}. Photons are well suited to carrying quantum information owing to their relatively weak interaction with the environment and compatibility with coherent optical operations \cite{o2007optical,flamini2019photonic,slussarenko2019photonic}. Their multiple degrees of freedom, including polarization, path, time bin, and transverse spatial modes, provide versatile resources for encoding and manipulating quantum information.

Polarization- and path-encoded photonic systems have enabled the implementation of quantum gates and circuits \cite{walther2005experimental,reck1994experimental,clements2016optimal}. However, realizing arbitrary high-dimensional unitary transformations with conventional interferometric networks can require substantial optical resources, complicating scaling and reconfiguration \cite{wang2020integrated,bogaerts2020programmable}. Transverse spatial modes offer an alternative degree of freedom for encoding quantum information, providing access to a high-dimensional computational state space within a single optical field \cite{erhard2020advances,forbes2025progress,goel2026quantum}. Using this resource requires flexible control of transformations among spatial modes, a fundamental capability for quantum operations in spatial-mode processors \cite{divincenzo2000physical}. Multi-plane light conversion (MPLC) enables the programmable implementation of such transformations through successive phase modulation and free-space propagation \cite{morizur2010programmable,labroille2014efficient}. Joint optimization of the phase profiles allows complex transformations to be implemented within a unified optical architecture, making MPLC a promising component of high-dimensional photonic processors.

MPLC serves two complementary functions in spatial-mode information processing. First, it enables programmable coherent transformations within a chosen spatial-mode basis, allowing the implementation of high-dimensional quantum gates and other linear optical operations. Previous studies have demonstrated spatial-mode quantum gates \cite{Brandt:20,wang2024ultrahigh} and programmable transformations of high-dimensional photonic states \cite{PhysRevLett.126.123601,kupianskyi2024all}, including entangled photons \cite{lib2022processing,PhysRevLett.134.210202}. Second, MPLC enables transformations between spatial-mode bases for mode sorting \cite{fontaine2019laguerre,kupianskyi2023high,goel2023simultaneously}, mode multiplexing \cite{labroille2014efficient,Wen:21,lyu2026empowering}, and measurement-basis transformations \cite{lib2022processing,lib2024resource,Lib:25} for state analysis and readout.  Together, these capabilities provide a reconfigurable optical platform for computational-state manipulation and measurement. Beyond implementing individual quantum operations or spatial-mode transformations, a natural question is how the programmability of MPLC can be exploited to realize increasingly complex computational operations within a compact optical architecture. 

In this work, we experimentally demonstrate Grover's search algorithm in a discrete-position basis using programmable MPLC. Grover's algorithm provides a representative computational task in which repeated coherent operations amplify the amplitudes of marked states \cite{grover1996fast,PhysRevLett.79.325}. Rather than implementing the oracle and diffusion operations sequentially \cite{kwiat2000grover,bhattacharya2002implementation,puentes2004optical}, we compile the overall transformation for a prescribed number of iterations into a single MPLC transformation. By reprogramming the phase masks of the same optical system, we demonstrate searches with different search-space dimensions, marked-state configurations, and iteration counts. This approach illustrates the potential of MPLC for reconfigurable, algorithm-specific operations in high-dimensional photonic information processing.

\section{Principle}
\subsection{Grover's algorithm}
Grover's algorithm achieves a quadratic reduction in oracle query complexity for unstructured search relative to classical search in the standard query model. Starting from a uniform superposition of $N$ computational basis states, the algorithm iteratively applies an oracle $O$ followed by a diffusion operator $D$ \cite{nielsen2000quantum}. The oracle applies a $\pi$ phase shift to the marked-state amplitudes, whereas the diffusion operator inverts all amplitudes about their mean. Their successive application amplifies the marked-state amplitudes through coherent interference. One iteration is represented by the unitary operator $G=DO$. For $M$ marked states in an $N$-dimensional search space, the total marked-state probability after $R$ iterations is $P_{\mathcal M}(R)=\sin^2[(2R+1)\theta]$, where $\theta=\arcsin\sqrt{M/N}$. The integer iteration count closest to the first maximum of the continuous theoretical probability curve is
\begin{equation}
R_{\mathrm{opt}}=\operatorname{round}\left(\frac{\pi}{4\theta}-\frac{1}{2}\right).
\end{equation}
The overall transformation after $R$ iterations is the unitary operator $G^R=(DO)^R$. In the uncompiled Grover circuit, each iteration contains one oracle operation, so $R$ also denotes the logical oracle count.

\subsection{MPLC}

MPLC synthesizes spatial-mode transformations through successive phase modulations and free-space propagation. Coherent interference redistributes the optical field among transverse spatial modes, while optimization of the phase profiles establishes the desired input--output mapping. Here, we implement both the single-iteration operator $G$ and the multi-iteration operator $G^R=(DO)^R$ as single composite spatial-mode transformations.

For each search configuration, we optimized five phase profiles using the wavefront matching (WFM) algorithm \cite{sakamaki2007new} and the full set of input--output mode pairs specified by $G^R$. At each plane, the phase correction was calculated from the local overlap between the forward-propagating input fields and the corresponding backward-propagating target fields. Maintaining high transformation fidelity across all modes generally requires more phase planes as the dimensionality increases. Given our fixed five-plane architecture and the uniform superposition input $|s\rangle$ of Grover's algorithm, we assigned a larger weight to the mode pair $(|s\rangle,G^R|s\rangle)$ for the 8- and 16-dimensional searches, while retaining all other mode pairs in the optimization. Appendix \ref{appA} details the phase-update rule and weighting coefficients.

\subsection{Discrete Position Basis Encoding and Measurement}
\begin{figure*}[ht]
\centering
\fbox{\includegraphics[width=\textwidth]{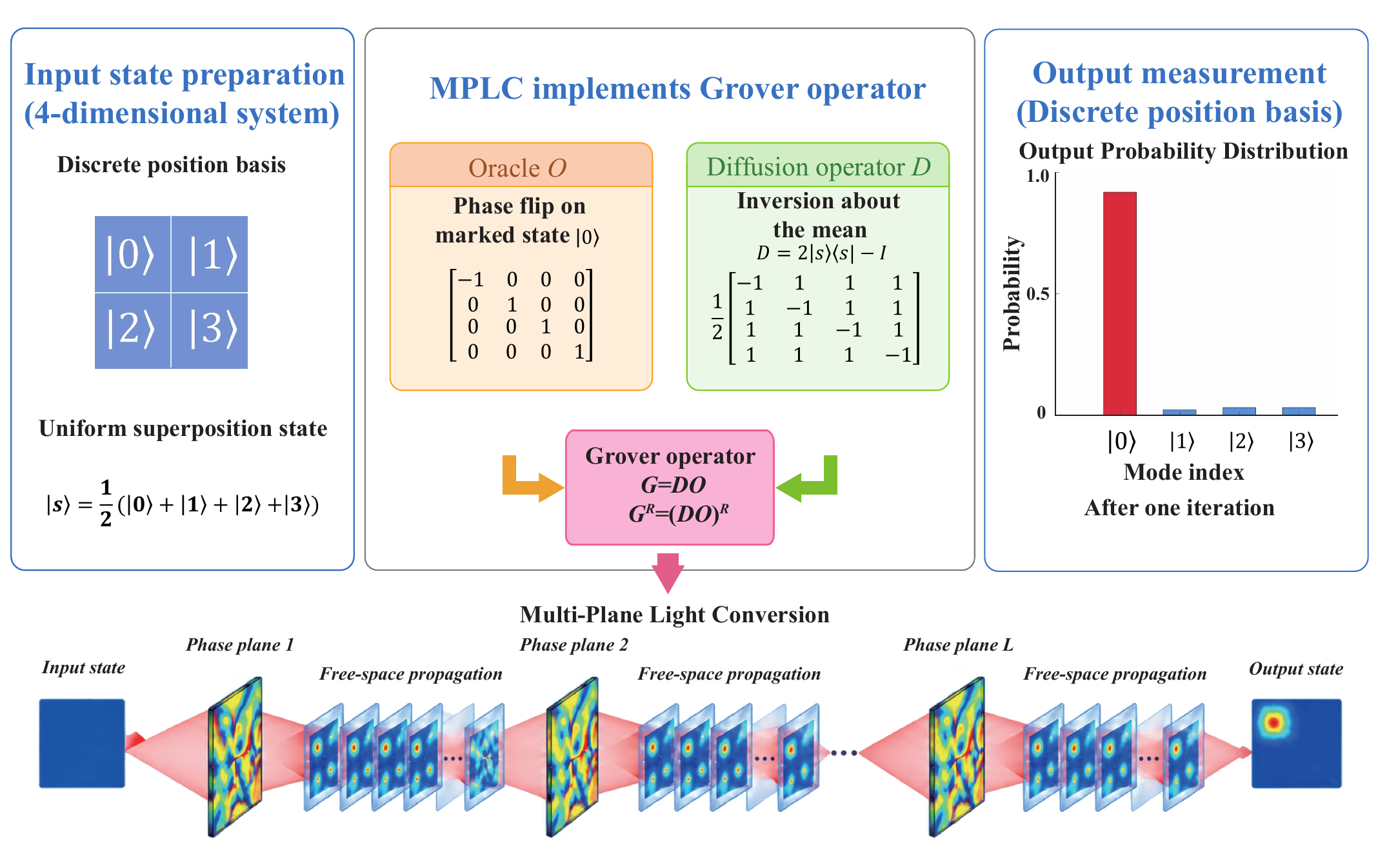}}
\caption{Principle of the MPLC-based implementation of Grover's algorithm. A four-dimensional search with $|0\rangle$ as the marked state is illustrated. The input is prepared in a uniform superposition of the four computational basis states. The oracle $O$ applies a phase flip to the marked state, and the diffusion operator $D$ inverts the amplitudes about their mean. The overall transformation $G^R=(DO)^R$ is compiled into a single MPLC transformation by jointly optimizing the phase profiles of multiple planes. The output intensity distribution is measured in the discrete-position basis to obtain the corresponding normalized probabilities. The output diagram schematically illustrates marked-state amplification.}
\label{fig1}
\end{figure*}

To implement Grover's algorithm using MPLC, we encode the computational basis in discrete transverse positions (Figure \ref{fig1}). The optical field is partitioned into spatially separated macropixels, each representing a basis state $|j\rangle$ ($j=0,1,\ldots,N-1$) \cite{o2005pixel,valencia2020high,nape2023quantum}.  An $N$-dimensional search space thus comprises $N$ spatially separated pixel modes. A general state in this basis is expressed as
\begin{equation}
|\psi\rangle=\sum_{j=0}^{N-1}c_j|j\rangle,
\label{eq1}
\end{equation}
where $c_j$ is the complex amplitude of the $j$th mode and $P_j=|c_j|^2$ is its measurement probability for a normalized state. This encoding maps database elements directly to spatial locations, allowing the output probability distribution to be obtained from the intensity distribution recorded by a camera. For equal-area macropixels, the normalized intensity of each macropixel gives the corresponding measurement probability. The search-space dimension can be varied by adjusting the macropixel size within a fixed spatial area. This encoding enables direct computational-basis readout without additional spatial-mode projection optics \cite{bolduc2013exact,forbes2016creation} or mode sorters \cite{berkhout2010efficient,mirhosseini2013efficient}.

To quantify search performance, we define the total marked-state probability for a set $\mathcal M$ of $M$ marked states as
\begin{equation}
P_{\mathcal M}=\sum_{j\in\mathcal M}P_j.
\end{equation}
Relative to the uniform input, for which $P_{\mathcal M}^{(0)}=M/N$, the marked-state enhancement factor is
\begin{equation}
\eta_{\mathcal M}=\frac{P_{\mathcal M}}{P_{\mathcal M}^{(0)}}=\frac{N}{M}P_{\mathcal M}.
\end{equation}
We quantify agreement between the theoretical and experimental output distributions using the distribution fidelity
\begin{equation}
F_{\mathrm{TE}}=\left(\sum_{j=0}^{N-1}\sqrt{P_j^{\mathrm{th}}P_j^{\mathrm{exp}}}\right)^2,
\label{eq5}
\end{equation}
where $P_j^{\mathrm{th}}$ and $P_j^{\mathrm{exp}}$ denote the normalized theoretical and experimental probabilities, respectively. This metric quantifies agreement between probability distributions rather than the fidelity of the underlying quantum states or transformations.

\section{Results and Discussion}\label{sec3}

\begin{figure}[htbp]
\centering
\fbox{\includegraphics[width=0.5\linewidth]{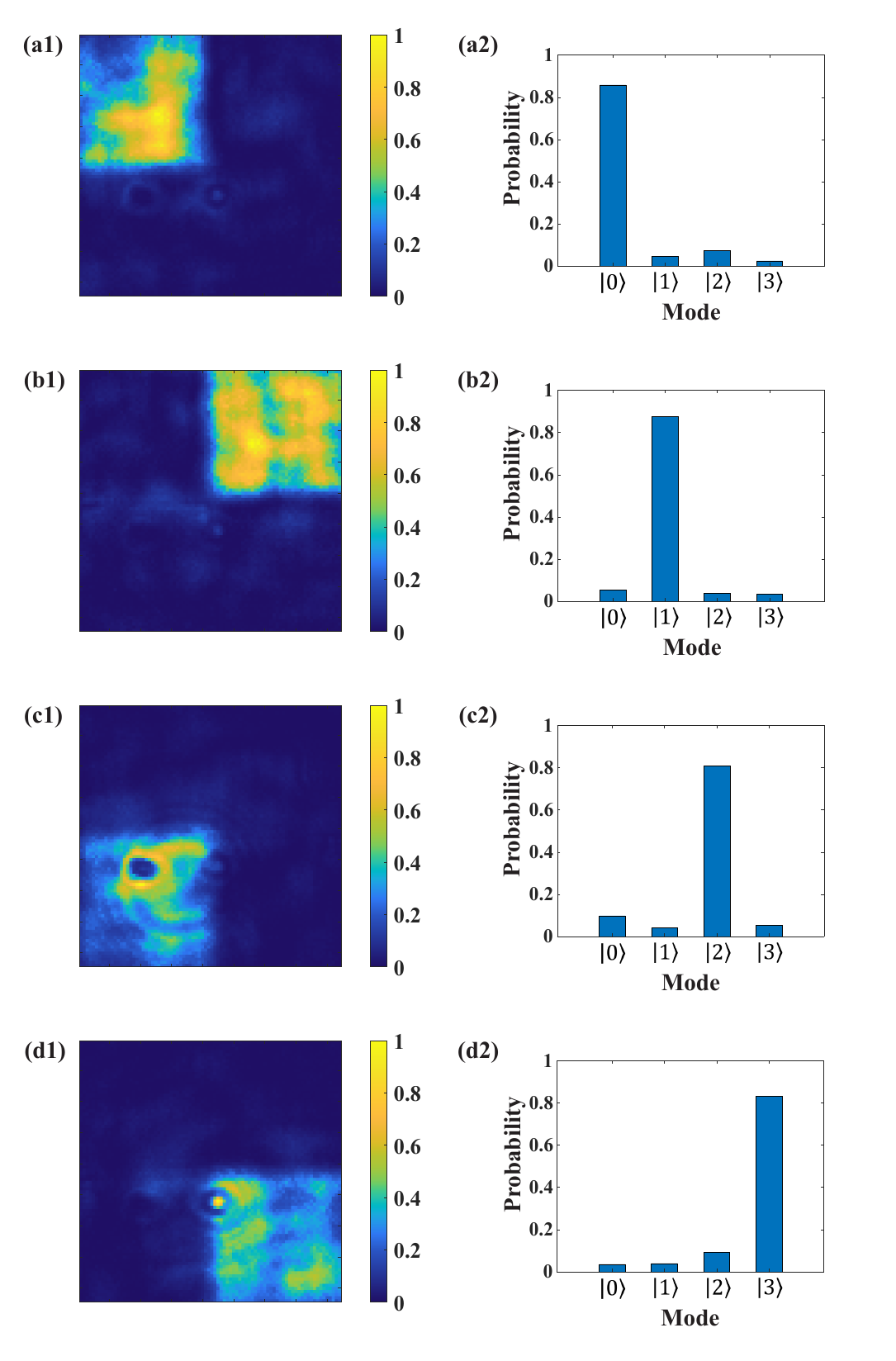}}
\caption{Experimental results of 4-dimensional Grover's algorithm for different marked states. (a1)--(d1) Measured normalized spatial intensity distributions for the marked states $|0\rangle$, $|1\rangle$, $|2\rangle$, and $|3\rangle$, respectively. (a2)--(d2) Corresponding computational-basis probability distributions extracted from the measured intensities.}
\label{fig2}
\end{figure}

We first demonstrate Grover's algorithm in a 4-dimensional discrete-position basis, where the output probability distribution can be directly read out from the spatial intensity distribution recorded by a camera. As shown in Figure \ref{fig2}, each of the four basis states is selected in turn as the marked state to assess the 
reconfigurability of the search operation. Figure \ref{fig2}(a1)–(d1) show the measured intensity distributions, and Figure \ref{fig2}(a2)–(d2) show the corresponding computational-basis probabilities. For each configuration, the output intensity is concentrated at the marked position, while the intensities at unmarked positions are suppressed. The mean marked-state probability is 84.33\%, corresponding to a 3.37-fold enhancement relative to the uniform input. Despite deviations from the ideal unit success probability, the results exhibit the characteristic amplitude amplification of Grover's algorithm. Because the ideal output is entirely concentrated in the marked state after one iteration, the distribution fidelity in Eq \ref{eq5} reduces to the measured marked-state probability (Table \ref{tab1}).

\begin{table}[htbp]%
\centering %
\caption{Experimental performance of four-dimensional Grover's algorithm for different marked states.\label{tab1}}%
\begin{tabular*}{\linewidth}{@{\extracolsep\fill}cccc@{\extracolsep\fill}}
\hline
\textbf{Target state} & \textbf{$P_{\mathcal{M}}$}  & \textbf{$\eta_{\mathcal{M}}$}  & \textbf{$F_{\mathrm{TE}}$}  \\
\hline
$\lvert 0\rangle$ & 85.83\% & $3.43\times$ & 85.83\% \\
$\lvert 1\rangle$ & 87.45\% & $3.50\times$ & 87.45\% \\
$\lvert 2\rangle$ & 80.80\% & $3.23\times$ & 80.80\% \\
$\lvert 3\rangle$ & 83.24\% & $3.33\times$ & 83.24\% \\
\hline
Average & 84.33\% & $3.37\times$ & 84.33\% \\
\hline
\end{tabular*}
\end{table} 
\begin{figure}[htbp]
\centering
\fbox{\includegraphics[width=\linewidth]{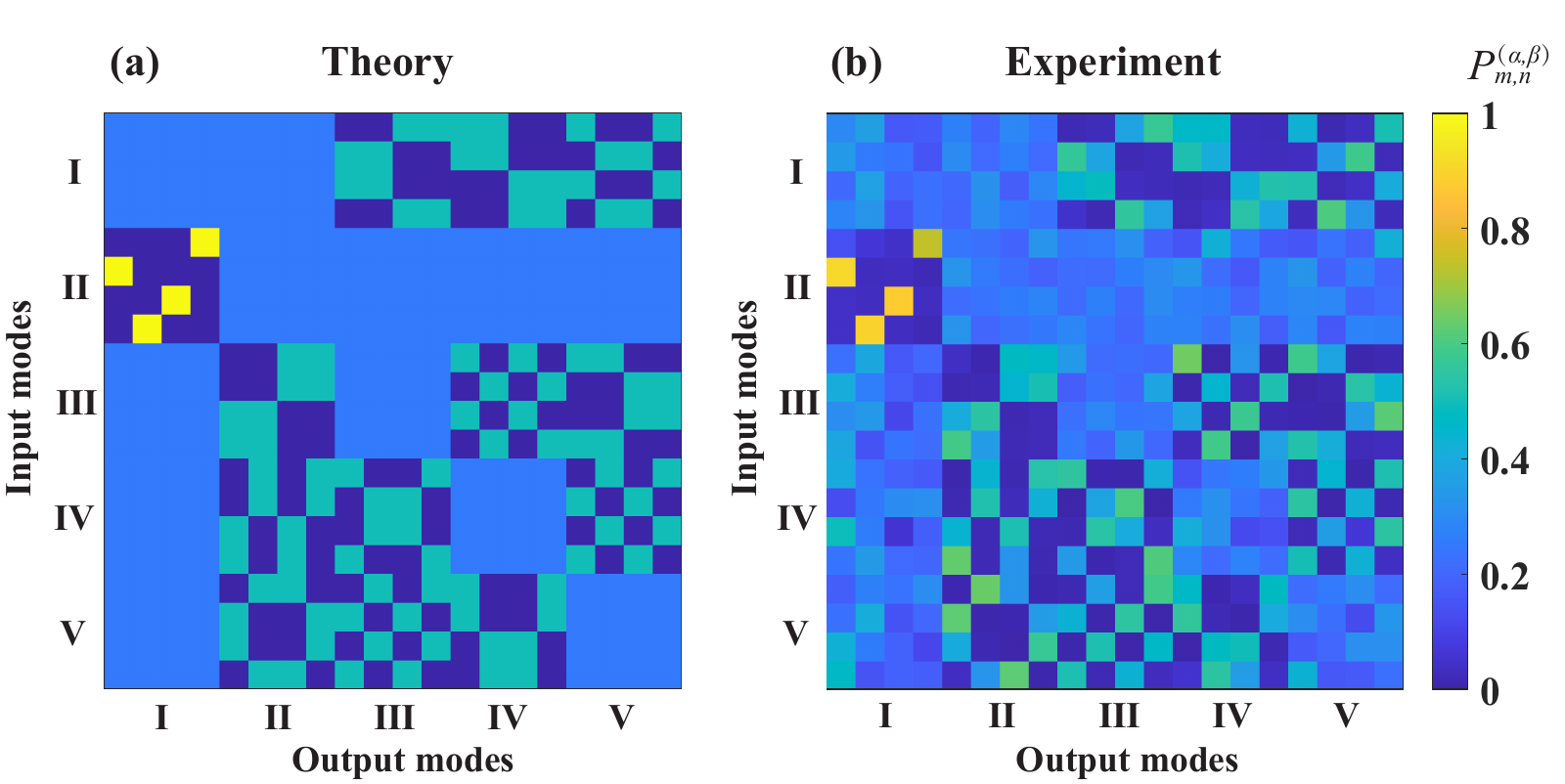}}
\caption{Theoretical and experimental results of a tomographically complete set of measurements for the Grover operator marking $\lvert 1\rangle$. (a) Theoretical results. (b) Experimental results. The 20 input states and 20 output measurement states are grouped according to the five MUBs (I–V), with four states in each basis.}
\label{fig3}
\end{figure}
\begin{figure}[ht]
\centering
\fbox{\includegraphics[width=\linewidth]{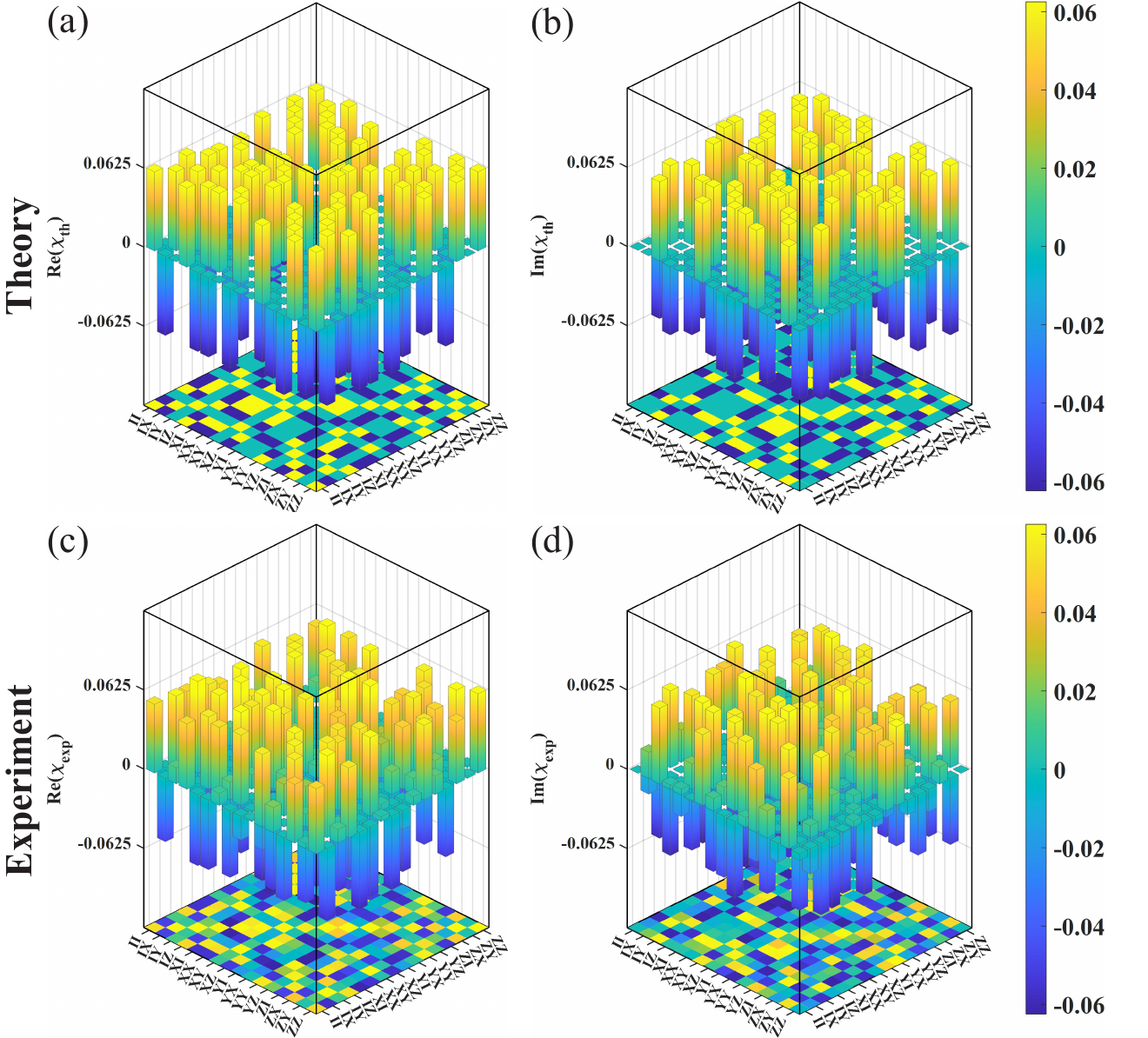}}
\caption{Ideal and experimentally reconstructed process matrices for the four-dimensional Grover transformation marking $|1\rangle$. (a,b) Real and imaginary parts of the ideal process matrix $\chi_{\mathrm{th}}$, respectively. (c,d) Corresponding parts of the reconstructed process matrix $\chi_{\mathrm{exp}}$. Both matrices are expressed in the Pauli product basis $\{A\otimes B\mid A,B\in\{I,X,Y,Z\}\}$, where $I$ is the identity and $X$, $Y$, and $Z$ are the Pauli matrices. Each axis label $AB$ denotes $A\otimes B$.}
\label{fig4}
\end{figure}

We further perform quantum process tomography (QPT) to evaluate the fidelity between the experimentally implemented process and the ideal quantum process corresponding to the 4-dimensional Grover operator \cite{chuang1997prescription,PhysRevLett.78.390}. All five mutually unbiased bases (MUBs) are used for input-state preparation and output-state measurement. For these measurements, the camera is replaced by a fiber-coupled single-photon avalanche diode (SPAD) for photon-counting detection. The input-state preparation and output-state projection masks are superimposed on the first and last MPLC phase masks, respectively. For each of the 20 input states, photon counts are recorded for all four outcomes in each of the five measurement bases. The experimental process matrix $\chi_{\mathrm{exp}}$ is reconstructed by maximizing the likelihood of the observed counts subject to complete positivity and trace preservation. Figures \ref{fig3} and \ref{fig4} show the tomographic probabilities and reconstructed process matrix, respectively, for the process marking $|1\rangle$, which yields a process fidelity of 90.09\%. Across the four marked-state configurations, the process fidelities range from 87.26\% to 90.09\%, with a mean of 88.63\% (Appendix \ref{appB}). Deviations from the ideal quantum processes may arise from imperfect orthogonality between spatial modes,the finite SLM spatial resolution and phase-modulation accuracy, and optical misalignment.
 
\begin{figure}[htbp]
\centering
\fbox{\includegraphics[width=0.5\linewidth]{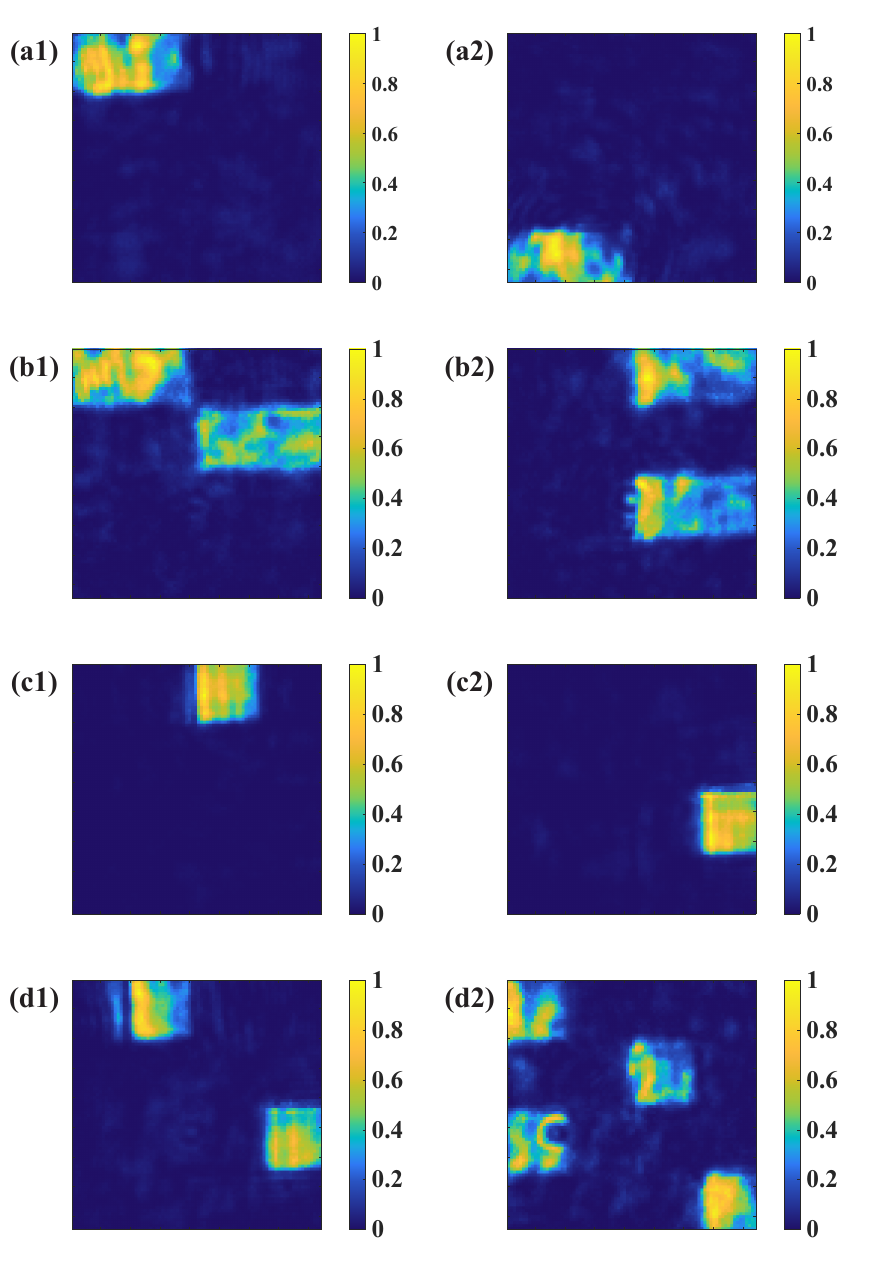}}
\caption{Measured normalized spatial intensity distributions for Grover search in 8- and 16-dimensional spaces. (a1,a2) 8-dimensional single-target searches. (b1,b2) 8-dimensional two-target searches. (c1,c2) 16-dimensional single-target searches. (d1,d2) 16-dimensional searches with two and four marked states, respectively. The color bars indicate normalized intensity.}
\label{fig5}
\end{figure}
\begin{table}[htbp]%
\centering %
\caption{Experimental performance of high-dimensional single- and multiple-target Grover searches.\label{tab2}}%
\begin{tabular*}{\linewidth}{@{\extracolsep\fill}cccccc@{\extracolsep\fill}}
\hline
\textbf{Dimensionality} &\textbf{Target state} & \textbf{$R$}  & \textbf{$P_{\mathcal{M}}$}  & \textbf{$\eta_{\mathcal{M}}$}  & \textbf{$F_{\mathrm{TE}}$}  \\
\hline
$8$&$\lvert 0\rangle$ &$2$& 80.11\% & $6.41\times$ & 94.69\% \\
$8$&$\lvert 6\rangle$ &$2$& 78.55\% & $6.28\times$ & 93.66\% \\
$8$&$\lvert 0\rangle,\lvert 3\rangle$ &$1$& 84.92\% & $3.40\times$ & 84.80\% \\
$8$&$\lvert 1\rangle,\lvert 5\rangle$ &$1$& 84.55\% & $3.38\times$ & 84.54\% \\
$16$&$\lvert 2\rangle$ &$3$& 83.79\% & $13.41\times$ & 93.26\% \\
$16$&$\lvert 11\rangle$ &$3$& 80.04\% & $12.81\times$ & 91.88\% \\
$16$&$\lvert 1\rangle,\lvert 11\rangle$ &$2$& 73.65\% & $5.89\times$ & 89.34\% \\
$16$&$\lvert 0\rangle,\lvert 6\rangle,\lvert 8\rangle,\lvert 15\rangle$ &$1$& 81.44\% & $3.26\times$ & 81.22\% \\
\hline
\end{tabular*}
\end{table}

We then extend the search to 8- and 16-dimensional spaces (Figure \ref{fig5}) using weighted WFM optimization while retaining the same five-plane MPLC architecture. At these dimensions, we evaluate the performance of Grover's algorithm using the fidelity between the experimentally measured and ideal output probability distributions for a uniform-superposition input. Two single-target configurations are investigated in each dimension. In all four configurations, the measured intensity is concentrated at the marked position and suppressed elsewhere. The mean distribution fidelity of 93.37\% indicates close agreement with the theoretical output distributions. We further investigate searches with two marked states in both dimensions and four marked states in the 16-dimensional space. The intensity is enhanced at the selected positions, while unmarked modes remain comparatively weak. Table \ref{tab2} summarizes the results in Figure \ref{fig5}, obtained at the integer iteration count closest to the first theoretical probability maximum for each configuration.

\begin{figure}[htbp]
\centering
\fbox{\includegraphics[width=0.5\linewidth]{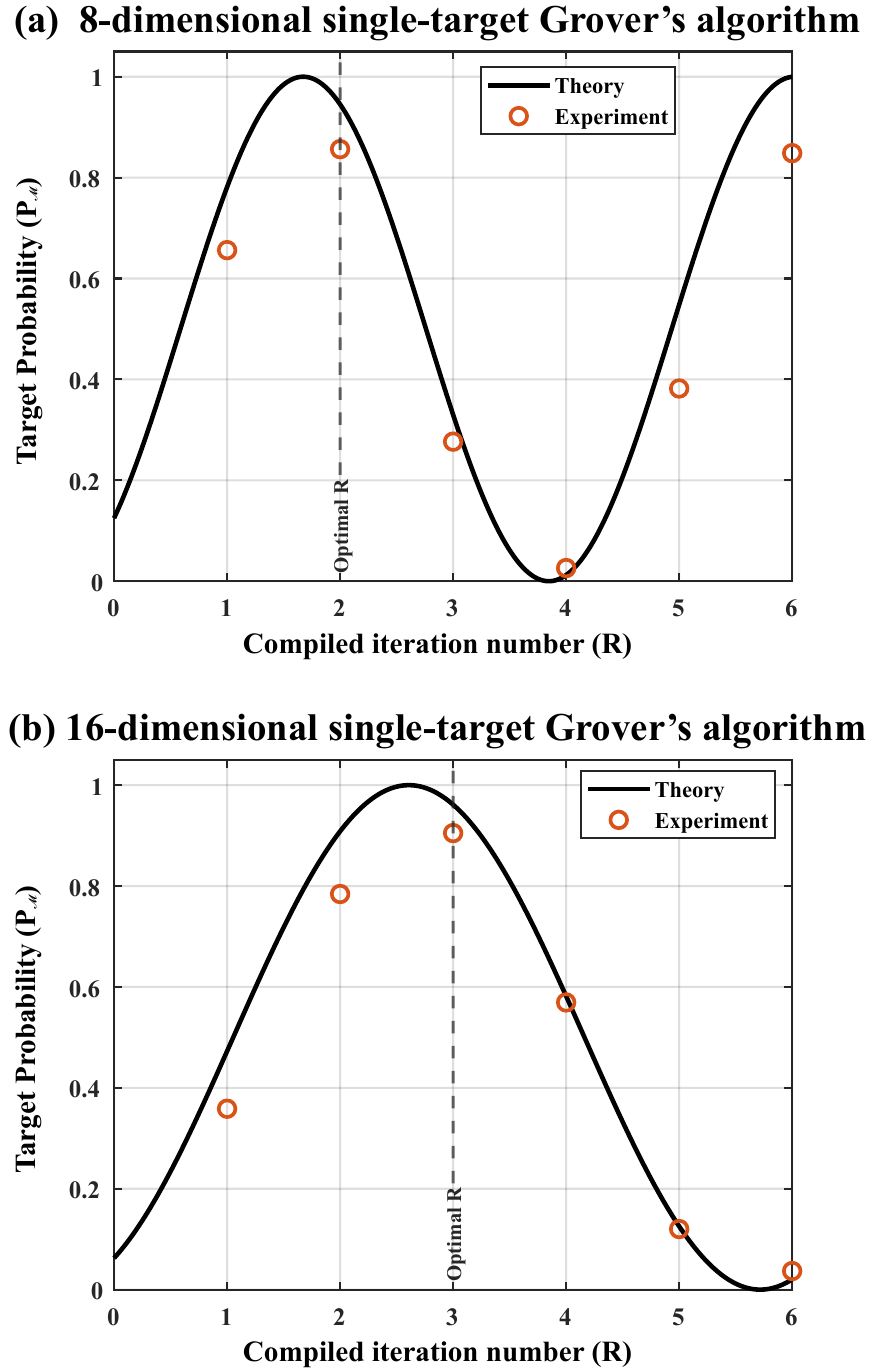}}
\caption{Marked-state probability $P_{\mathcal M}$ as a function of the compiled iteration count $R$ for single-target Grover searches in (a) 8- and (b) 16-dimensional spaces. Solid black curves denote theoretical predictions, orange circles denote experimental measurements, and vertical dashed lines indicate the integer iteration counts nearest to the first theoretical probability maxima. Each experimental point was obtained with an independently optimized set of five phase profiles. The data in Figures \ref{fig5} and \ref{fig6} were acquired independently.}
\label{fig6}
\end{figure}

To investigate the iteration dependence of Grover's algorithm, we independently compile $G^R$ into the 5-plane MPLC for each integer $R$ from 1 to 6 and measured the marked-state probability (Figure \ref{fig6}). For the 8-dimensional single-target search, the measured probability reaches its first maximum at $R=2$, falls to nearly zero at $R=4$, and then increases. For the 16-dimensional search, the maximum occurs at $R=3$, followed by a decrease. The shift of the first maximum and the slower oscillation with increasing dimension are consistent with the square-root iteration scaling of Grover's algorithm (Appendix \ref{appC}). Although quantitative deviations from the theoretical curves remain, the measurements reproduce the characteristic oscillatory behavior.

Taken together, these results demonstrate that MPLC can implement a range of Grover operators within a unified optical architecture. Phase-mask reprogramming accommodates different search-space dimensions, marked-state configurations, and prescribed iteration counts without increasing the physical optical depth over the investigated range. Although the experiments employ classical coherent light, classical field amplitudes and single-photon probability amplitudes evolve according to the same mode-transfer matrix in a linear optical system. Coherent-light measurements can therefore characterize spatial-mode transformations relevant to single-photon quantum information processing \cite{Rahimi-Keshari:13}. This task-level reconfigurability provides a new route to implementing computational operations in high-dimensional photonic information processing.

\section{Conclusions}\label{sec4}

We have experimentally demonstrated Grover's algorithm in a discrete-position basis using programmable MPLC. By compiling the prescribed operator into a single composite unitary for each configuration, the same 5-plane architecture accommodates different search dimensions, marked-state configurations, and iteration counts through phase-mask reprogramming alone. Process tomography characterizes the 4-dimensional implementations, while higher-dimensional measurements reproduce the characteristic iteration-dependent amplitude amplification of Grover's algorithm. These results establish a compact optical approach to reconfigurable, computational operations. Extending this approach to more complex algorithms and larger computational spaces will require improved transformation fidelity, reduced optical loss and mode crosstalk, and greater system stability. The ability of MPLC to implement programmable high-dimensional computational operations highlights its potential as a key building block for photonic quantum processors.
\section{Experimental Setup and Details}\label{sec5}

\begin{figure}[htbp]
\centering
\fbox{\includegraphics[width=\linewidth]{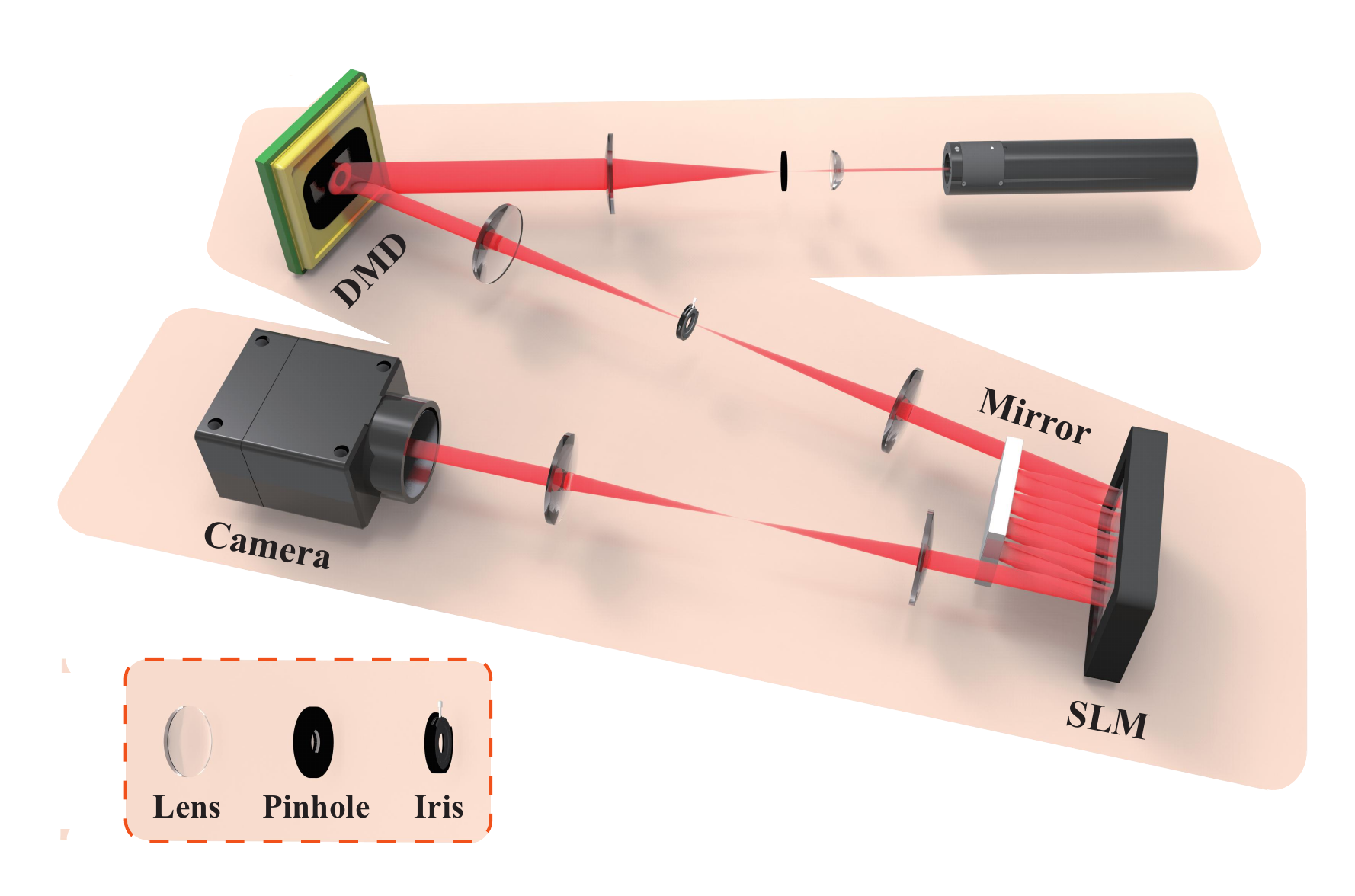}}
\caption{Experimental setup for the MPLC-based implementation of Grover's algorithm. The laser beam is spatially filtered to obtain the fundamental Gaussian mode and modulated by a DMD to prepare a uniform superposition of the computational basis states. The MPLC consists of an SLM displaying five phase profiles and a mirror in a folded configuration. After five phase modulations on the SLM, a $4f$ system relays the output to the camera for spatial intensity measurements. For process tomography, the camera is replaced by a fiber-coupled SPAD for sequential projective measurements.}
 \label{fig7}
\end{figure}

The experimental setup is shown in Figure \ref{fig7}. A He--Ne laser operating at 632.8~nm provides coherent illumination. A neutral density filter (NDF) controls the optical intensity. The beam is subsequently spatially filtered and collimated using a microscope objective, pinhole, and collimating lens to obtain an approximately collimated fundamental Gaussian mode.
The collimated beam is incident on a digital micromirror device (DMD), which shapes it into a square profile with a side length of approximately 0.7~mm through programmable modulation. A $4f$ filtering system with unit magnification relays the beam to the MPLC system. Distinct transverse positions within the square beam profile encode the computational basis states.

The MPLC comprises a spatial light modulator (SLM) and a square mirror in a folded configuration, with a free-space propagation distance of 75.9~mm between adjacent phase planes. The beam undergoes five successive phase modulations on the SLM and five corresponding reflections from the mirror to implement the prescribed transformation. The SLM has a pixel pitch of $12.5~\mu\mathrm{m}$, and each phase plane occupies a $160\times160$-pixel region. After the fifth modulation, a second $4f$ system relays the output field to the detection system. A camera records the spatial intensity distributions, whereas a fiber-coupled SPAD is used for projective measurements in process tomography.

For each camera image, we subtracted the mean background intensity and divided the region of interest into $N$ equal-area macropixels corresponding to the computational basis states. The measurement probability of state $|j\rangle$ was calculated as $P_j=\bar I_j/\sum_{k=0}^{N-1}\bar I_k$, where $\bar I_j$ is the mean background-subtracted intensity of the $j$th macropixel. For process tomography, the projected optical signals were detected using a SPAD at a typical count rate of approximately 200~kcps. Photon counts were acquired with the same integration time for all projection measurements. The raw counts were used to reconstruct the process matrix via maximum-likelihood estimation (MLE). For each input state, the projection probabilities were obtained by normalizing the counts within each measurement basis as $P_j=C_j/\sum_{k=0}^{N-1}C_k$, where $C_j$ is the photon count for the $j$th projection outcome.

\subsection*{Conflicts of Interest}

The authors declare no conflicts of interest.

\subsection*{Data Availability Statement}

The data that support the findings of this study are available from the corresponding author upon reasonable request.

\bibliographystyle{ieeetr}
\bibliography{refs.bib}
\clearpage

\myappendix{Weighted Wavefront Matching}\label{appA}
\setcounter{figure}{0}
\setcounter{table}{0}
\setcounter{equation}{0}
\renewcommand{\thefigure}{A\arabic{figure}}
\renewcommand{\thetable}{A\arabic{table}}
\renewcommand{\theequation}{A\arabic{equation}}
For higher-dimensional Grover's algorithm, a fixed number of phase planes increasingly constrains the achievable mode-conversion fidelity. Since Grover's algorithm starts from a uniform superposition, we use weighted WFM to prioritize the transformation of this input while retaining the full set of mode pairs associated with the target Grover operator. The phase profile at each plane is updated according to the weighted local overlap between the forward- and backward-propagating fields:
\begin{equation}
\Delta\Phi_t(x,y)=-\arg\left[\sum_{k=1}^{K}w_k E_{k,t}^{(\mathrm{f})}(x,y)E_{k,t}^{(\mathrm{b})*}(x,y)\right].
\end{equation}
Here, $E_{k,t}^{(\mathrm{f})}(x,y)$ and $E_{k,t}^{(\mathrm{b})}(x,y)$ denote the complex amplitudes of the forward-propagating $k$th input field and the corresponding backward-propagating target field at modulation plane $t$, respectively. $K$ is the number of prescribed mode pairs, and $w_k$ is the nonnegative real weight assigned to the $k$th pair. The weights remain fixed across all phase planes and optimization iterations, allowing the relative optimization priority of each pair to be adjusted. In the higher-dimensional searches, the pair associated with the uniform superposition is assigned a larger weight $w_s$, while all other pairs share a common weight $w_o$. The calculated phase correction $\Delta\Phi_t(x,y)$ is added to the existing phase profile at each update. This weighted optimization prioritizes the transformation required by Grover's algorithm without increasing the number of phase planes.

\myappendix{MUB-Based Quantum Process Tomography}\label{appB}
\begin{figure*}[htbp]
\centering
\fbox{\includegraphics[width=.7\textwidth]{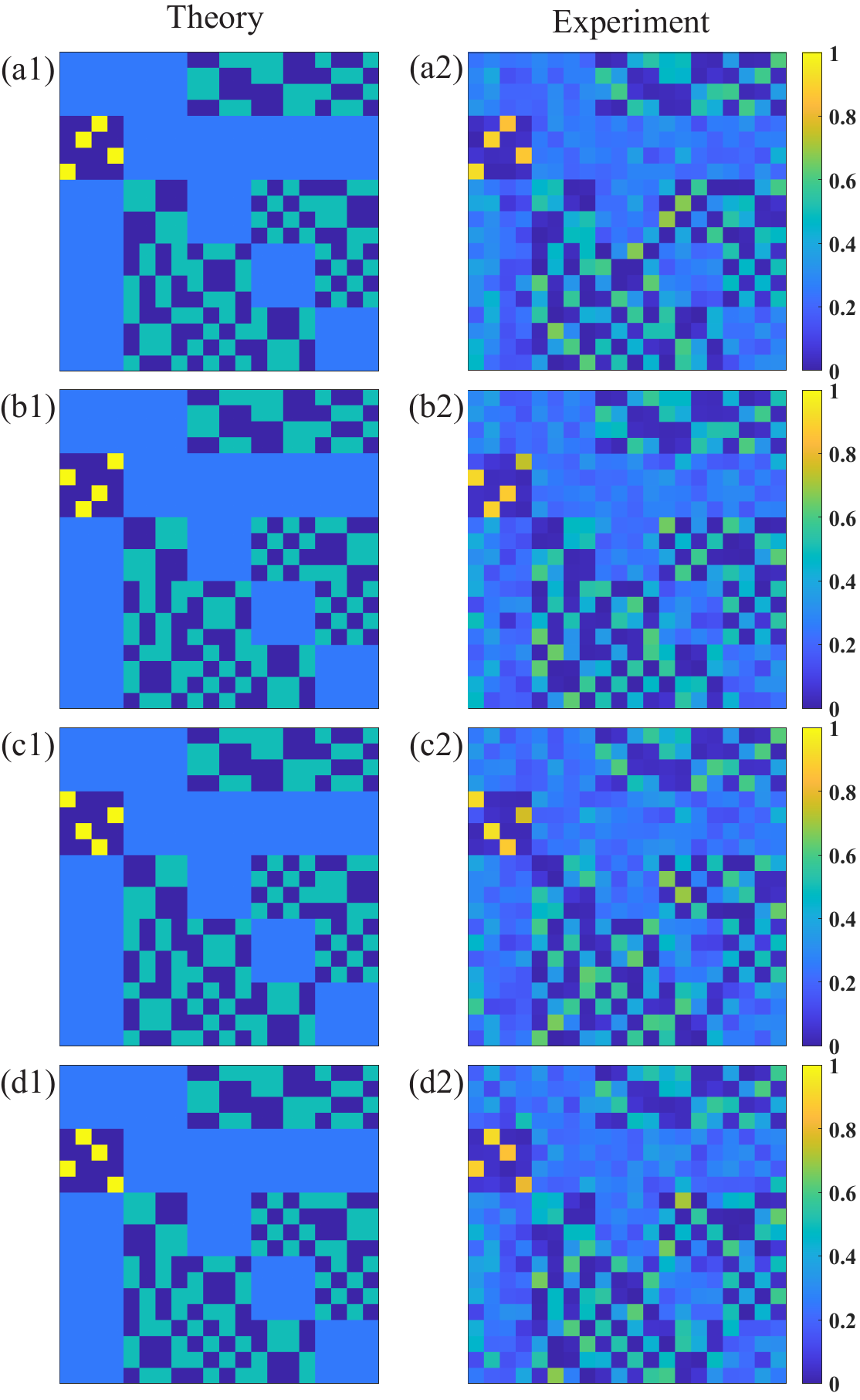}}
\caption{Theoretical and experimental tomographic probability matrices for the four-dimensional Grover transformations marking $|0\rangle$, $|1\rangle$, $|2\rangle$, and $|3\rangle$ (rows a--d, respectively). The left and right columns show theoretical and experimental projection probabilities, respectively. The vertical axis indexes the 20 input states, and the horizontal axis indexes the 20 output projectors, grouped by MUBs $U_1$--$U_5$.}
\label{figa1}
\end{figure*}
We characterize the four-dimensional implementations using all five MUBs for input-state preparation and output-state projection. The basis matrices used in the experiment are
\[
U_1=\begin{pmatrix}1&0&0&0\\0&1&0&0\\0&0&1&0\\0&0&0&1\end{pmatrix},
\]
\[
U_2=\frac{1}{2}\begin{pmatrix}1&1&-1&1\\-1&1&1&1\\1&-1&1&1\\-1&-1&-1&1\end{pmatrix},
\]
\[
U_3=\frac{1}{2}\begin{pmatrix}-1&-1&1&-1\\i&-i&-i&-i\\-i&i&-i&-i\\-1&-1&-1&1\end{pmatrix},
\]
\[
U_4=\frac{1}{2}\begin{pmatrix}-i&i&i&-i\\i&-i&i&-i\\-1&-1&1&1\\-1&-1&-1&-1\end{pmatrix},
\]
\[
U_5=\frac{1}{2}\begin{pmatrix}-i&i&i&i\\-1&1&-1&-1\\i&i&i&-i\\-1&-1&1&-1\end{pmatrix}.
\]
The $a$th column of $U_k$ represents the basis state $|\psi_{k,a}\rangle$, where $k=1,\ldots,5$ and $a=1,\ldots,4$.

All 20 MUB states are sequentially prepared as inputs and measured using all 20 output projectors. The preparation and projection masks are superimposed on the first and last MPLC phase masks, respectively. For each input state and measurement basis, the photon counts are normalized over the four outcomes to obtain the probabilities shown in Figure \ref{figa1}. The experimental process matrix is reconstructed from the raw counts using MLE subject to complete positivity and trace preservation. No explicit correction for mode-dependent losses is applied.

For each marked state, the ideal Grover operator is expanded as $G=\sum_{m=1}^{16}c_mE_m$ in the Pauli product basis $E_m\in\{I,X,Y,Z\}^{\otimes2}$. The basis operators satisfy $\operatorname{Tr}(E_m^\dagger E_n)=4\delta_{mn}$, so $c_m=\operatorname{Tr}(E_m^\dagger G)/4$. The ideal process matrix is $\chi_{\mathrm{th}}=\mathbf{c}\mathbf{c}^\dagger$, where $\mathbf{c}=(c_1,\ldots,c_{16})^{\mathrm{T}}$. Under this convention, both process matrices have unit trace. Since $\chi_{\mathrm{th}}$ has rank one, the process fidelity reduces to
\begin{equation}
F_{\mathrm{pro}}=\operatorname{Tr}(\chi_{\mathrm{th}}\chi_{\mathrm{exp}})=\mathbf{c}^\dagger\chi_{\mathrm{exp}}\mathbf{c}.
\end{equation}
Figure \ref{figa1} compares the theoretical and measured MUB probabilities for the four marked-state configurations. Panels (a1)--(d1) show the theoretical predictions for $|0\rangle$, $|1\rangle$, $|2\rangle$, and $|3\rangle$, respectively, while panels (a2)--(d2) show the corresponding measurements. Table~A1 summarizes the process fidelities obtained from the reconstructed matrices. These fidelities quantify agreement with the ideal processes and do not quantify the absolute optical transmission efficiency.
\begin{table}[htbp]%
\centering
\caption{Process fidelities of the four-dimensional Grover transformations for different marked states.}
\begin{tabular}{cc}
\hline
Target state & Process fidelity $F_{\mathrm{pro}}$  \\
\hline
$\lvert 0\rangle$ & 89.81\%  \\
$\lvert 1\rangle$ & 90.09\%  \\
$\lvert 2\rangle$ & 87.26\%  \\
$\lvert 3\rangle$ & 87.36\% \\
\hline
Average & 88.63\% \\
\hline
\end{tabular}
\label{taba1}
\end{table}

\myappendix{Iteration-Dependent Amplitude Oscillation}\label{appC}
The oscillatory marked-state probability of Grover's algorithm arises from state rotation within a two-dimensional invariant subspace spanned by the superpositions of marked and unmarked states. For an $N$-dimensional search space containing $M$ marked states, the initial uniform superposition is
\[
|s\rangle=\sin\theta|w\rangle+\cos\theta|r\rangle,\qquad
\theta=\arcsin\sqrt{\frac{M}{N}},
\]
where $|w\rangle$ and $|r\rangle$ denote the normalized superpositions of marked and unmarked states, respectively. Each Grover iteration rotates the state by $2\theta$. After $R$ iterations, the total marked-state probability is
\[
P_{\mathcal M}(R)=\sin^2[(2R+1)\theta].
\]
For a uniform initial state and ideal Grover operations, the amplitude of each marked state is therefore
\[
A_t(R)=\frac{1}{\sqrt M}\sin[(2R+1)\theta].
\]
The marked-state probability initially increases, reaches its first maximum, and then decreases with further iterations. For $M/N\ll1$, the continuous iteration count corresponding to the first maximum is approximately
\[
R_{\mathrm{peak}}\approx\frac{\pi}{4}\sqrt{\frac{N}{M}}-\frac12.
\]
The integer iteration count nearest to the first maximum is obtained using Eq. \ref{eq1}. For single-target searches with $N=4$, 8, and 16, the corresponding integer counts are 1, 2, and 3, respectively; for an 8-dimensional search with two marked states, the count is 1. This dimension-dependent rotation accounts for the oscillatory behavior observed in Figure \ref{fig6}.

\end{document}